\documentclass[11pt]{article}

\usepackage[T1]{fontenc}
\usepackage[utf8]{inputenc}
\usepackage{mathptmx}            
\usepackage[margin=1in]{geometry}
\usepackage{amsmath,amssymb}
\usepackage{graphicx}
\usepackage{booktabs}
\usepackage{array}
\usepackage{threeparttable}
\usepackage[font=small,labelfont=bf,skip=4pt]{caption}
\usepackage[round,authoryear]{natbib}
\usepackage{microtype}
\usepackage[hidelinks]{hyperref}

\graphicspath{{figures/}}

\newcommand{\PDR}{\mathit{PDR}}
\newcommand{\DS}{\mathit{DS}}
\newcommand{\Zm}{\mathop{Z}\limits_{m}}
\newcommand{\Ibar}{\overline{I_{2}}}
\providecommand{\doi}[1]{doi:\href{https://doi.org/#1}{#1}}

\title{Bayesian Approach to Nonlinear Structural Model Parameter
Updating using Visual Damage Indicators}

\author{%
Budhaditya De\textsuperscript{1}\quad\quad Henry V.\ Burton\textsuperscript{2}\\[8pt]
{\small\textsuperscript{1}Ph.D.\ Candidate, Department of Civil and Environmental
Engineering, University of California, Los Angeles}\\
{\small\textsuperscript{2}Professor, Department of Civil and Environmental
Engineering, University of California, Los Angeles}}

\date{
Engineering Mechanics Institute Conference 2025, Anaheim, California,
May 27--30, 2025}

\begin{document}

\maketitle

\begin{abstract}
Accurate post-earthquake damage prediction relies on estimating
engineering demand parameters (EDPs) like drifts and rotations etc.,
which are sensitive to material parameter uncertainties. This study
introduces a Bayesian parameter estimation framework that updates
initial material model parameter distributions using visual damage
indicators and related drift-based damage state (DS) limits as
evidence. EDPs from multiple nonlinear simulations with randomized
parameters are used to update the parameter priors via Bayes' theorem.
The resulting posterior parameter estimates improve simulated EDP
alignment with experimental data, enhancing the accuracy of structural
response predictions. This approach enables more reliable
post-earthquake damage and loss assessment in non-instrumented
structures during a seismic event.
\end{abstract}

\section{Introduction}
\label{sec:intro}

Accurate post-earthquake damage and loss assessment requires reliable
engineering demand parameters (EDPs), which are sensitive to assumed
material properties. Model parameter updating refines these assumptions
using observed responses. Prior approaches have used peak responses
\citep{Yu2022}, cumulative demands \citep{Ebrahimian2017}, ambient
vibration data \citep{Jaishi2005}, and residual drifts from sequential
seismic events \citep{De2025} as evidence. Although data from
instrumented buildings can enhance these methods, such data is often
unavailable during or after an earthquake event because most buildings
are not equipped with sensors.

This study introduces a Bayesian model updating approach using
post-earthquake visual damage indicators---e.g., concrete cracking,
spalling, and exposed rebar---as evidence. These observations are
linked to drift-based damage state (DS) thresholds previously
established in the research literature. Nonlinear response analyses
with random parameter samples identify instances where peak drifts fall
within these DS thresholds, which then inform the Bayesian updating.
The method is applied to a reinforced concrete structural wall (RCSW)
specimen tested at ETH Zurich, improving global and local responses
with the updated parameters, and aligning model outputs more with
experimental results. A fuller treatment is presented by
\citet{De2026}.

\section{Methodology}
\label{sec:method}

This section formulates the mathematical background of the proposed
updating technique. Consider a model parameter $\theta_{k}$ from a set
of parameters $(\theta_{1}, \theta_{2}, \theta_{3}, \ldots,
\theta_{n})$ having a prior parametric distribution. This distribution
can be converted to an equivalent empirical one by generating random
samples and then grouping them into bins and computing the probability
that the parameter value falls within each bin.

Nonlinear response history analyses using the parameter samples within
each bin are conducted and the corresponding peak drift ratios ($\PDR$)
are recorded. Based on the presence of visual damage indicators (VDI)
after an event, the structure can be assumed to exist in a particular
damage condition (DC) where the PDRs are bound by the corresponding
limits (e.g., $\DS_{1}$ and $\DS_{2}$) of that DC. Accordingly, event
$I_{1}$ can be considered where the PDRs exceed $\DS_{1}$ (i.e.,
$I_{1} = \{\DS_{1} < \PDR_{i}\}$, where $i$ is the number of the
simulation performed using the model parameter corresponding to that
same index) and $\Ibar$ is the event that the PDRs do not exceed the
upper damage state ($\DS_{2}$ in this illustrative case)
($\Ibar = \{\DS_{2} \geq \PDR_{i}\}$). Based on this information, the
parameter prior probabilities within each bin can be updated using
Bayes' theorem as given below,
\begin{align}
P\left(\theta_{k,i} \mid I_{1}\right) &=
  \frac{P\left(I_{1} \mid \theta_{k,i}\right) P\left(\theta_{k,i}\right)}
       {\sum_{j} P\left(I_{1} \mid \theta_{k,j}\right) P\left(\theta_{k,j}\right)}
  \label{eq:update1}\\[4pt]
P\left(\theta_{k,i} \mid I_{1} \cap \Ibar\right) &=
  \frac{P\left(\Ibar \mid \theta_{k,i} \cap I_{1}\right) P\left(\theta_{k,i} \mid I_{1}\right)}
       {\sum_{j} P\left(\Ibar \mid \theta_{k,j} \cap I_{1}\right) P\left(\theta_{k,j} \mid I_{1}\right)}
  \label{eq:update2}
\end{align}

Equation~\eqref{eq:update1} represents the parameter updating based on
$I_{1}$ where $P(\theta_{k,i})$ is the prior probability and
$P(I_{1} \mid \theta_{k,i})$ is the likelihood of observing $I_{1}$ in
the $i^{\text{th}}$ bin given $\theta_{k}$
(Equation~\ref{eq:lik1}). $P(\theta_{k,i} \mid I_{1} \cap \Ibar)$
represents the final updated probability of $\theta_{k}$ being in bin
$i$ and $P(\Ibar \mid \theta_{k,i} \cap I_{1})$ is the likelihood of
occurrence of $\Ibar$ under the combined effect of $\theta_{k,i}$ and
$I_{1}$ computed using Equation~\ref{eq:lik2}.
\begin{align}
P\left(I_{1} \mid \theta_{k,i}\right) &=
  \Zm\left(F_{I_{1}}\left(\PDR_{m,k,i}\right)\right) =
  \Zm\left(\int_{0}^{\PDR_{m,k,i}} f_{L_{1}}(x)\, dx\right)
  \label{eq:lik1}\\[4pt]
P\left(\Ibar \mid \theta_{k,i} \cap I_{1}\right) &=
  1 - \Zm\left(F_{I_{2} \mid I_{1}}\left(\PDR_{m,k,i}\right)\right)
  \label{eq:lik2}
\end{align}
where $F_{I_{1}}$ is the cumulative distribution function (CDF) value
of $\DS_{1}$ at the simulated $\PDR$ for the $m^{\text{th}}$ random
$\theta_{k}$ sample in bin $i$. Since there are multiple samples within
each bin, the most probable CDF value (i.e., mode, represented by $Z$)
is considered for $P(I_{1} \mid \theta_{k,i})$. A similar procedure
follows for the evaluation of $P(\Ibar \mid \theta_{k,i} \cap I_{1})$
with the computation of the CDF $F_{I_{2} \mid I_{1}}$ discussed later
in the paper. The advantage of following such a procedure is that each
discreet bin can be treated as a separate independent event.

\section{Application Example}
\label{sec:application}

To demonstrate the effectiveness of the proposed updating method, it is
applied to a scaled 3-story reinforced concrete structural wall (RCSW)
identified as WDH4, which was tested at the ETH Zurich shake table
\citep{Lestuzzi2007}. The wall specimen had a story height of 1.36~m, a
width of 0.9~m, and thickness of 0.1~m. It featured continuous vertical
and horizontal reinforcement across two curtains along the width,
supplemented by confined boundary regions.

\subsection{Modeling of the wall WDH4}
\label{sec:modeling}

The wall WDH4 was modeled as a 2D planar rectangular structural system
in OpenSees. Two shear-flexure interaction (SFI) MVLEM-2D
\citep{Kolozvari2015} wall elements were utilized for each story. For
each SFI MVLEM-2D element, 10 Fixed strut angle models (FSAM)
\citep{Kolozvari2015} were used with different reinforcement ratios for
unconfined and confined concrete. The \emph{Concrete07} and
\emph{Steel02} uniaxial material stress-strain models are used for
concrete and reinforcing steel, respectively. A leaning P-$\Delta$
column was also added with the floor weights that are not tributary to
the wall. An axial load of $0.03A_{g}f_{c}$ was applied on the wall per
the specifications of the experiment.

\subsection{Prior distributions of Model parameters and Damage State drift limits}
\label{sec:priors}

Prior distributions for the model parameters were determined from the
literature and summarized in Table~\ref{tab:priors}.

\begin{table}[htbp]
\centering
\caption{Prior model parameter distributions}
\label{tab:priors}
\small
\begin{tabular}{@{}p{0.34\linewidth}llp{0.22\linewidth}@{}}
\toprule
Parameter & Dist.\ type & Dist.\ parameters & References \\
\midrule
\multicolumn{4}{@{}c@{}}{\emph{Reinforcing Steel}} \\
\midrule
Yield strength ($f_{y}$) (MPa) & Normal & $\mu = 460$, $\sigma = 33.41$ & \citet{JCSS2001} \\
Elastic Modulus ($E_{s}$) (GPa) & Gamma & $\alpha = 266$, $\beta = 0.78$ & \citet{Blondeel2018} \\
Hardening ratio ($b$) & Gamma & $\alpha = 11.1$, $\beta = 0.002$ & Following $E_{s}$ \\
\midrule
\multicolumn{4}{@{}c@{}}{\emph{Concrete}} \\
\midrule
Unconfined strength ($f_{cu}$) (MPa) & Lognormal & $\mu_{\ln} = 36$, $\sigma_{\ln} = 0.06$ & \citet{JCSS2001} \\
Strain at $f_{cu}$ ($\varepsilon_{cu}$) & Lognormal & $\mu_{\ln} = 0.0018$, $\sigma_{\ln} = 0.15$ & \citet{JCSS2001} \\
Confined strength ($f_{cc}$) (MPa) & Lognormal & $\mu_{\ln} = 50$, $\sigma_{\ln} = 0.06$ & Following $f_{cu}$ \\
Strain at $f_{cc}$ ($\varepsilon_{cc}$) & Lognormal & $\mu_{\ln} = 0.0038$, $\sigma_{\ln} = 0.20$ & Following $\varepsilon_{cu}$ \\
Elastic Modulus ($E_{c}$) (GPa) & Gamma & $\alpha = 45$, $\beta = 0.77$ & \citet{Blondeel2018} \\
Tensile strength ($f_{ct}$) (MPa) & Lognormal & $\mu_{\ln} = 4.15$, $\sigma_{\ln} = 0.20$ & Following $f_{ct}$ \\
\bottomrule
\end{tabular}
\end{table}

Based on the study by \citet{Munoz2024} as part of the FEMA P-2335
project, the distributions of DS drift limits for conforming
flexure-controlled RCSWs are quantified in Table~\ref{tab:ds}.

\begin{table}[htbp]
\centering
\caption{DS distributions for conforming flexure in RCSWs}
\label{tab:ds}
\small
\begin{tabular}{@{}lp{0.45\linewidth}ll@{}}
\toprule
Damage state (\%) & Damage description & Dist.\ type & Parameters \\
\midrule
DS1  & Hairline flexural cracks, yielding of rebars. & Lognormal & $\mu_{\ln} = 0.58$, $\sigma_{\ln} = 0.12$ \\
DS1b & Cover concrete spalling at extreme edges, rebar buckling not observed. & Lognormal & $\mu_{\ln} = 1.2$, $\sigma_{\ln} = 0.48$ \\
DS2  & Component strength loss due to rebar buckling in boundary regions. & Lognormal & $\mu_{\ln} = 2.01$, $\sigma_{\ln} = 0.68$ \\
DS3  & Fracture of buckled rebars, crushing of core concrete in boundary. & Lognormal & $\mu_{\ln} = 2.96$, $\sigma_{\ln} = 0.69$ \\
\bottomrule
\end{tabular}
\end{table}

\subsection{Parameter updating for WDH4}
\label{sec:updating}

A total of 4,500 random samples were generated for all model parameters
using Monte Carlo sampling, followed by nonlinear response history
analyses (NRHA) under an unscaled ground motion created for soft soils
\citep{Lestuzzi2007}. Peak roof drifts were recorded for each
simulation. Based on the observed damage in WDH4---horizontal flexural
cracks without rebar exposure and minor boundary cover concrete
spalling---drifts were assumed to fall within DS1 and DS1b. Parameter
updating was then performed using
Equations~\eqref{eq:update1}--\eqref{eq:lik2}, with distributions
discretized into 25 bins for all parameters, except for elastic moduli
($E_{s}$ and $E_{c}$), which used 30 bins.

The computation of $F_{I_{2} \mid I_{1}}$ followed \citet{Yazgan2009}
assuming statistically uncorrelated damage states with a drift ratio
factor difference of two or more as satisfied by DS1 and DS1b in
Equation~\ref{eq:cond}.
\begin{equation}
F_{I_{2} \mid I_{1}}\left(\PDR_{m,k,i}\right) =
\begin{cases}
0 & \text{if } F_{I_{1}}\left(\PDR_{m,k,i}\right) = 0\\[4pt]
F_{I_{2}}\left(\PDR_{m,k,i}\right) \big/ F_{I_{1}}\left(\PDR_{m,k,i}\right)
  & \text{if } F_{I_{1}}\left(\PDR_{m,k,i}\right) \neq 0
\end{cases}
\label{eq:cond}
\end{equation}

\section{Results and Discussion}
\label{sec:results}

\begin{figure}[tbp]
\centering
\includegraphics[width=\linewidth]{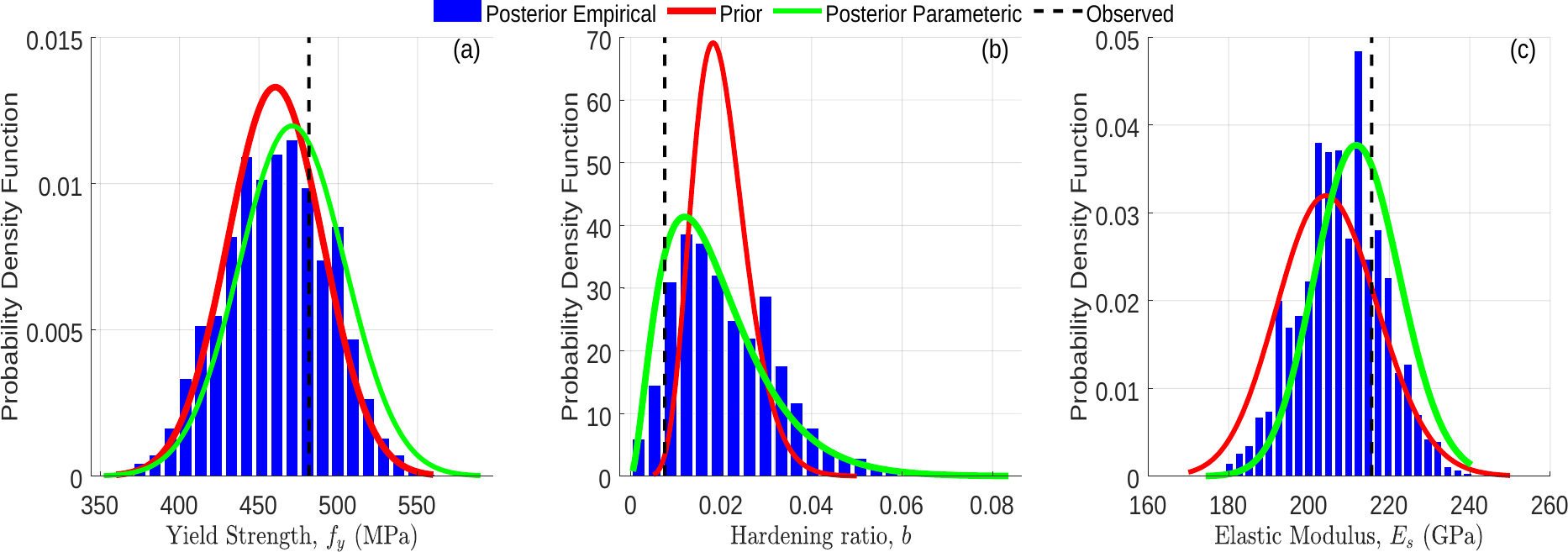}
\caption{Prior and posterior probability distributions along with the
true values of the steel model parameters (a) $f_{y}$, (b) $b$ and
(c) $E_{s}$.}
\label{fig:steel}
\end{figure}

\begin{figure}[tbp]
\centering
\includegraphics[width=0.92\linewidth]{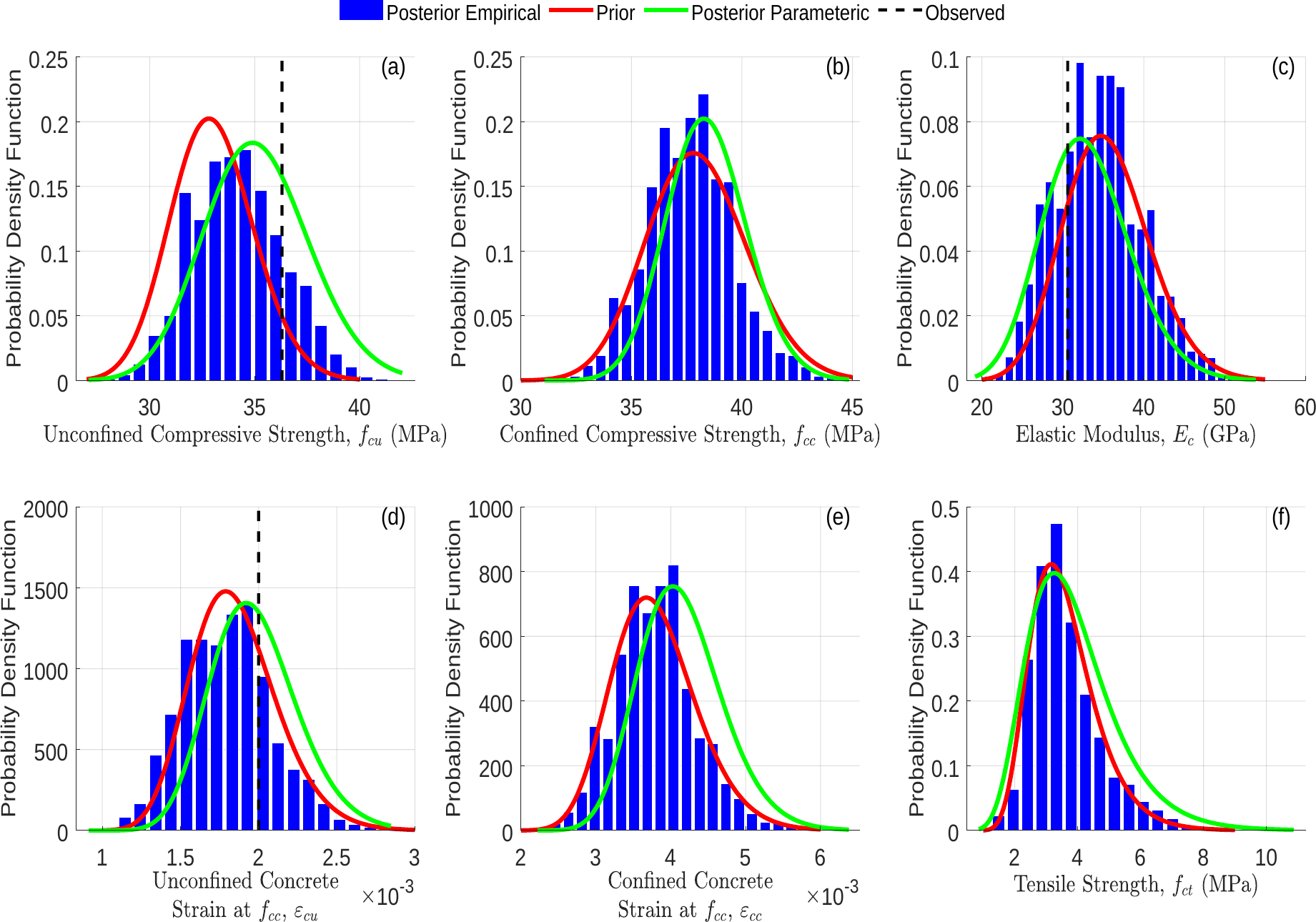}
\caption{Prior and posterior probability distributions along with true
values of the concrete model parameters (a) $f_{cu}$,
(b) $\varepsilon_{cu}$, (c) $E_{c}$, (d) $f_{cc}$, (e) $\varepsilon_{cc}$
and (f) $f_{ct}$.}
\label{fig:concrete}
\end{figure}

Figures~\ref{fig:steel} and~\ref{fig:concrete} show the updated steel
and concrete model parameters. For comparison purposes, parametric
posterior distributions were derived from these empirical histograms,
with the mean taken as the bin center with the highest probability
(maximum-a-posteriori, MAP estimate) and variance computed from samples
generated using a kernel density fit. Table~\ref{tab:means} presents
the mean errors between the prior/posterior parameter estimates and
experimentally reported values.

\begin{table}[htbp]
\centering
\begin{threeparttable}
\caption{Comparing the prior and posterior means to the reported
parameter values.}
\label{tab:means}
\small
\begin{tabular}{@{}lccccc@{}}
\toprule
Parameter & Prior Mean & Posterior (MAP) Mean & True value & \% Error (Prior) & \% Error (Posterior) \\
\midrule
\multicolumn{6}{@{}c@{}}{\emph{Reinforcing Steel}} \\
\midrule
$f_{y}$ (MPa) & 460  & 471    & 481.4 & 4.45 & 2.16 \\
$b$           & 0.02 & 0.012  & 0.008 & 150  & 50   \\
$E_{s}$ (GPa) & 205  & 212.3  & 215.6 & 4.92 & 1.53 \\
\midrule
\multicolumn{6}{@{}c@{}}{\emph{Concrete}} \\
\midrule
$f_{cu}$ (MPa)      & 32     & 34.5    & 36.3   & 11.83 & 3.95 \\
$f_{cc}$ (MPa)      & 37     & 38.3    & NA\tnote{*} & NA & NA \\
$\varepsilon_{cu}$  & 0.0018 & 0.00195 & 0.002  & 10    & 2.5  \\
$\varepsilon_{cc}$  & 0.0038 & 0.004   & NA     & NA    & NA   \\
$E_{c}$ (GPa)       & 35     & 32      & 30.6   & 14.38 & 4.57 \\
$f_{ct}$ (MPa)      & 3.0    & 3.2     & NA     & NA    & NA   \\
\bottomrule
\end{tabular}
\begin{tablenotes}
\footnotesize
\item[*] \emph{NA: measured values ``Not Available'' i.e.\ not reported
in the experiment.}
\end{tablenotes}
\end{threeparttable}
\end{table}

\begin{figure}[tbp]
\centering
\includegraphics[width=0.5\linewidth,height=0.755\linewidth]{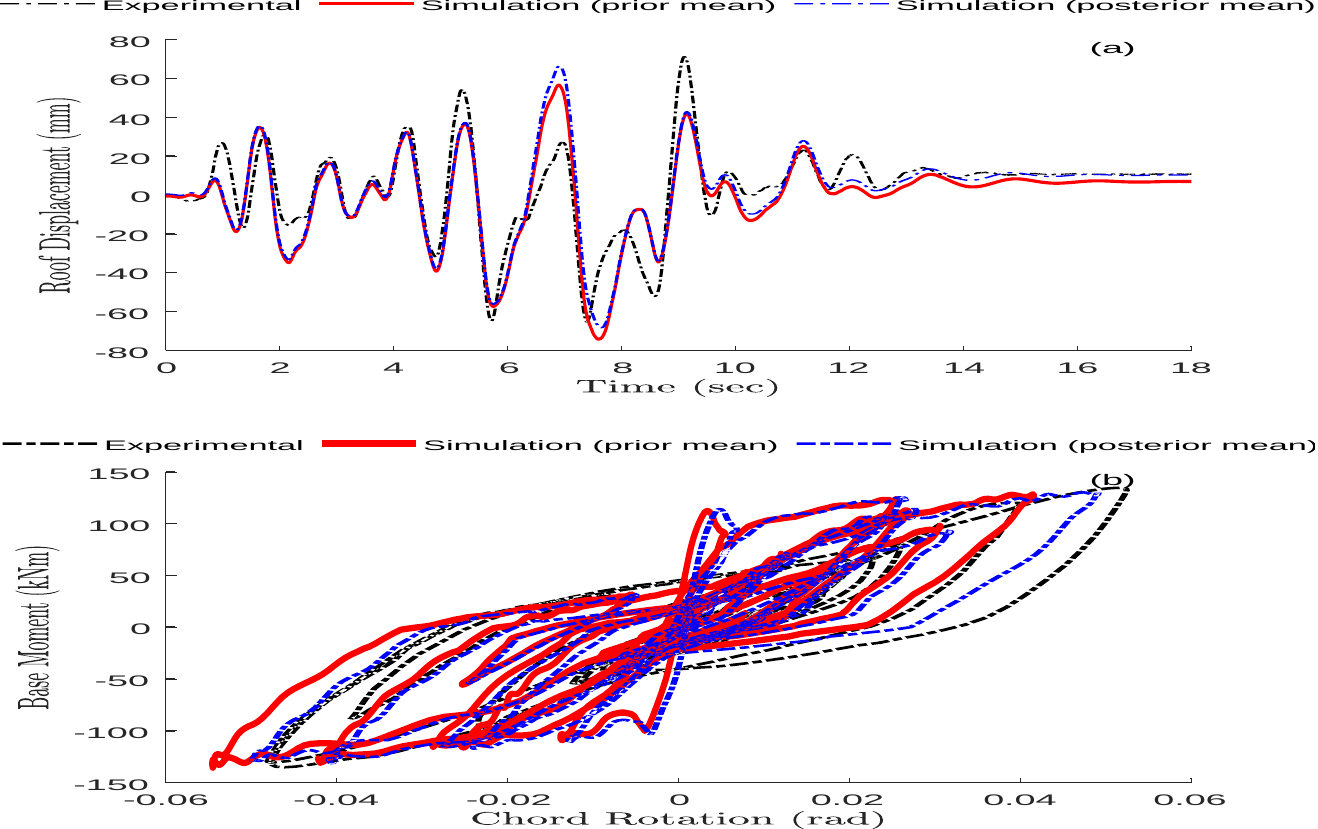}
\caption{(a) Roof displacement history, (b) Base moment-rotation
response.}
\label{fig:response}
\end{figure}

All parameters show significant improvement, with posterior means
closely matching the true values and yielding over two-fold enhancement
in estimation accuracy. To assess the impact, NRHA was performed using
both the prior and posterior mean estimates, and the global (roof
drift) and local (base moment-rotation) responses were compared with
experimental data. As shown in Figure~\ref{fig:response}, simulations
with posterior means capture peak and residual displacements better
(see Table~\ref{tab:edp}) and also replicate the base hysteresis
behavior closer to that observed in the test.

\begin{table}[htbp]
\centering
\caption{Comparison of simulated peak and residual roof displacements
based on the prior and posterior parameter means to the experimental
values}
\label{tab:edp}
\small
\begin{tabular}{@{}lccccc@{}}
\toprule
EDP (mm) & \shortstack{Simulation\\(prior mean)} & \shortstack{Simulation\\(posterior mean)} & True value & \% Error (Prior) & \% Error (Posterior) \\
\midrule
Peak disp     & 74.2 & 68.2 & 65.6  & 13.1 & 3.96 \\
Residual disp & 10.2 & 7.45 & 10.32 & 27.8 & 1.16 \\
\bottomrule
\end{tabular}
\end{table}

\section{Conclusions}
\label{sec:conclusions}

The proposed framework evidently shifts the model parameter estimates
towards their true observed values. The resulting simulated EDPs
capture the global and local responses of the structure closer to those
observed in the experiment and would hence improve the post-event
damage and loss estimation process in the PBEE methodology. The
influence of the input (i.e., ground motion) excitation uncertainty on
the parameter updating process was not considered here but will be a
topic of investigation in future studies. Overall, this study aims to
advance the domain of model parameter updating by leveraging visual
structural damages as evidence and bypasses the need for sensor-based
response measurement data from an event.


\end{document}